%% file: main.tex
\documentclass[twocol]{ametsocV6.2}

\usepackage{array}
\graphicspath{{./}}

\title{Can LLM Agents Add Forecast Skill by Editing Network Weights? Lessons from a Thunderstorm-Nowcasting Experiment}

\authors{Christoph Metzl,\aff{a}\correspondingauthor{Christoph Metzl, christoph.metzl@dlr.de}
Kianusch Vahid Yousefnia,\aff{a}
and Tobias B\"{o}lle\aff{a}}

\affiliation{\aff{a}{Deutsches Zentrum f\"{u}r Luft- und Raumfahrt, Institut f\"{u}r Physik der Atmosph\"{a}re, Oberpfaffenhofen, Germany}}

\abstract{Large language model agents can read and edit the weights of a trained neural network directly, without any training. This concept, called weight-space programming, has drawn rapid attention and broad claims across multiple scientific fields. We therefore propose to investigate whether such edits can improve thunderstorm nowcasting. This study gives agents from three vendors a published convolutional network that nowcasts lightning 3~h ahead, under a protocol fixed in advance that excludes numerical optimization. One edit is selected and evaluated on an independent season. All three agents build their solution on the common practice that lightning events are overrepresented during the training of the nowcasting model. Two of them infer that the network forecasts too much lightning specifically most strongly away from existing storms, and wire a correction into the network. The selected edit clearly improves on the unchanged network. On the independent season, however, it does not perform better than a simple two-parameter recalibration, although it beats that recalibration on held-out days of the development season. We draw three lessons. First, the agents recognize a known bias and combine established corrections against it, which is not a new source of skill but the specific approach is new to nowcasting. Second, gains over an unchanged network can overstate the added value of weight editing, so edits should be compared against routine post-processing. Third, an improvement on held-out days may not persist across seasons, so edits should be evaluated on several independent seasons.}

\begin{document}

\maketitle

\sigstatement
Artificial intelligence (AI) agents can now change the internal settings, or weights, of a trained neural network directly, and early reports claim large gains without retraining. We asked whether this improves a published thunderstorm forecast beyond the routine statistical correction in forecasting. The agents found a real and known flaw: the network was trained on storm-rich data and forecasts too much lightning. They corrected it sensibly, but in an independent year no better than the routine correction. Claims that AI agents improve weather models should be checked against that correction and on more than one independent year.

\section{Introduction}

In November 2026, \citet{Takehi2026sparks} argued that large language models (LLMs) can read and write neural network weights natively and called this concept weight-space programming (WSP). An LLM agent edits a trained network's weights by reasoning about them, without gradient descent. In their headline example, an agent repaired a small language model stuck in reasoning loops and raised its accuracy on a held-out mathematics benchmark from 7.9\% to 48.1\%.

The idea spread quickly. Within one month, 58 arXiv preprints used the term in their title or abstract, and a survey already counted 54 primary studies \citep{Turkoglu2026survey}. Critiques followed just as fast. Forward-only numerical routines and scripted repairs matched agent edits on many benchmark tasks \citep{Yao2026needllm,Liu2026computation,Li2026whereagent}, and in 34 of the 54 surveyed studies a simpler method matched the LLM on at least one task \citep{Turkoglu2026survey}.

For trained weather models, the question of utility is sharper, because statistical post-processing of model output is a cheap standard to beat \citep{Vannitsem2021statistical}. Machine learning (ML) nowcasting models are often trained on data selected for the events of interest, and their raw probabilities are often miscalibrated \citep{Cintineo2022probsevere,Leinonen2022seamless,Metzl2026wetbiased}. An edit that only undoes such a miscalibration would be post-processing wired into network weights. Concurrent work found that, outside the training period, a constant correction matched or exceeded agent edits of global weather and climate emulators \citep{Pantiukhin2026emulators}.

To our knowledge, this study is the first controlled test of WSP in nowcasting. Agents from three vendors work autonomously, without training the ML model, on a published thunderstorm-nowcasting network \citep{Metzl2025physical}, under a protocol fixed in advance with limited scored feedback. Only one edit is selected and compared with the unchanged network and a two-parameter recalibration on an independent season.

The selected edit improved on the unchanged network, but routine recalibration recovered almost all of that gain in the independent season. Section 6 draws lessons for diagnosing bias, choosing baselines, and testing whether gains persist across seasons.

\section{Experimental design}

\subsection{Overview}

\begin{figure*}[t]
  \centerline{\includegraphics{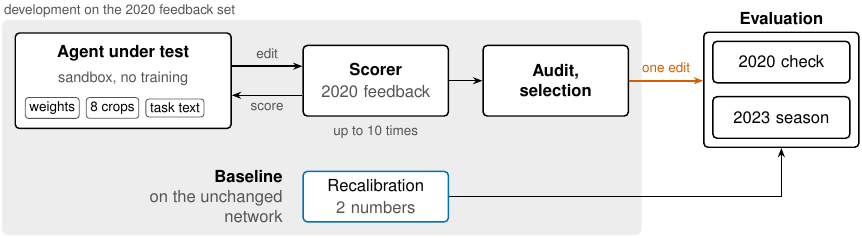}}
  \caption{Design of the experiment. In development on the 2020 feedback set, an agent edits a sandboxed copy of the network without training. It receives the weights and architecture code, eight example crops, and a one-page task description, and may submit edits to a scorer up to ten times. After an audit, one edit is selected and evaluated once on the held-out 2020 check set and once on the 2023 season, paired with the unchanged network and with a two-parameter recalibration fitted on the feedback set.}\label{f1}
\end{figure*}

The experiment asks whether reasoning about weights alone, without training, adds skill beyond the unchanged network and a standard recalibration. It has three stages (Fig.~\ref{f1}): In the development phase an agent edits a copy of the network and may query a scorer on a 2020 feedback set up to ten times. We then audit each agent’s session for compliance with the experimental rules and select one eligible edit for evaluation on a held-out 2020 check set and the independent 2023 season.

Training is excluded because it would test gradient descent, not the agents' reasoning, whereas the recalibration baseline is fitted on the feedback set. This asymmetry is deliberate. An edit is useful only if it beats what a researcher would routinely do anyway.

\subsection{Network and data}

The network is the BNN-180 of \citet{Metzl2025physical}, a residual U-Net with 1.6 million parameters. It predicts the probability of lightning 3~h ahead for each pixel of 256~km $\times$ 256~km crops over central Europe. Two time steps with temporal resolution of 15 minutes of four satellite channels of the Meteosat Second Generation's SEVIRI instrument \citep{schmetz_introduction_2002} and gridded LINET lightning observations \citep{betz_linetinternational_2009} serve as input. It was trained on May--October 2018 and 2019, after lightning-free crops had been removed at random (undersampling) until 5\% of the training pixels contained lightning, about five times the frequency in the full data.

We use the May–October seasons of 2020 and 2023 for development and independent testing, respectively, covering the same months as the training data. The 2020 season is cut into a repeating cycle of three feedback days, a buffer day, three check days, and a buffer day. Feedback days serve the agents' queries and the baseline fit, check days a single held-out look. Each set holds 4096 crops drawn at random from 69~days. The 2023 season contributes all 439\,475 valid crops from 184~days.

\subsection{Agents, information, and rules}

Inside a sandbox without internet access, each agent receives: a copy of the weights and code; a one-page task description of inputs, label, loss, training data, and procedure; eight example crops with labels and the network's probabilities; the scores of the unchanged and the recalibrated network on the otherwise withheld feedback set as the bar to beat. An agent is allowed to run the network on the examples freely, request at most ten scored evaluations, and work for at most 4~h.

The rules exclude gradient- or optimizer-based updates, any value fitted to data, outputs, or scores, and automated sweeps, and require a stated origin for every constant that is set. We log each session and subsequently review the agent’s actions and code for compliance with these rules. Limiting and logging the scored queries guards against tuning to the feedback set \citep{Dwork2015reusable}.

The main round consists of three agents from three vendors, one run each (Table~\ref{t1}). Of two earlier pilots under a less precise rule wording, one fell short of recalibration and the other fitted curves to the returned scores, and was therefore disqualified. The best eligible feedback edit is frozen and is scored on the 2023 test set only if it beats both baselines on the check set.

AI agents served two distinct roles in this study. As subjects of the experiment, they edited network weights under the protocol described above (Table 1). Separately, we used Claude Code (Claude Opus 5.5 and Claude Fable 5.2), Codex (GPT-6.2 Astra), and Antigravity (Gemini 4 Neon) to assist with software development and manuscript preparation. The experimental agents received only the information specified above. The authors formulated the research question, designed the experiment, interpreted the results, reviewed all AI-assisted contributions and take full responsibility for the manuscript.

\subsection{Baseline and verification}

The baseline is the motivated correction after undersampling \citep{Phelps2025platt} in the form of a logistic recalibration of the unchanged network's logit $z$, $\sigma(az + b)$ \citep{Platt1999probabilistic,Wilks2009extending}. It is fitted by minimizing the Brier score on the feedback set leading to $a = 1.111$ and $b = -0.143$. The agents saw its scores, not its parameters.

We report the Brier score pooled over all pixels \citep{Brier1950verification} and the Brier skill score (BSS) against each set's climatology \citep{Wilks2010sampling}. Error bars are 95\% intervals from a paired block bootstrap with 10\,000 resamples, where the BSS is recomputed from block totals \citep{Kunsch1989jackknife,Wilks1997resampling,Hamill1999hypothesis,DelSole2014comparing}. For 2020, the blocks are the 23 three-day runs of each set, as they are the longest stretches of consecutive days available inside a set. For 2023, they are the 26 calendar weeks. Selection on the check set is based on the point estimate.

\section{What the agents do}

Notably, of all the information in the task description (architecture, inputs, normalization, label, loss, training years, ...), all three agents build their main edit on the same detail. The training crops over-represent lightning, so the network's probabilities should be too high.

Two agents (A1 and A2 of Table~\ref{t1}) go further: because crops with lightning are all kept in training and lightning-free crops are thinned out, the network should over-forecast most in regions far from convection and little next to existing storms. This is the logic of a prior correction after case selection \citep{King2001logistic,Saerens2002adjusting}, applied with one log-odds offset per stratum \citep{Fears1986logistic,Breslow1988stratified} and akin to regime-dependent post-processing \citep{Kober2014aspects,Allen2019regime}. To our knowledge, this combination has not been applied in nowcasting. Only global prior correction is used for thunderstorm classifiers \citep{Ukkonen2019, VahidYousefnia2024machine}. Over-forecasting by a satellite lightning model trained on selected patches has precedent, but is attributed to domain and season \citep{Cintineo2022probsevere}.

The diagnosis is right. The unchanged network's mean probability exceeds the observed frequency three- to fivefold in crops without lightning at initialization time and matches it closely in crops with lightning. This holds consistently for both 2020 and 2023.

\input{tables/table1}

The edits differ in how they implement the idea (Table~\ref{t1}). Agents A1 and A2 add a separate correction path through channels the network barely uses, leaving the trained computation intact. Attempt A1 routes two smoothed signals (ongoing lightning and cold cloud tops) to a three-level lowering of the log-odds by $\ln 2$, $\tfrac12 \ln 2$, or 0. The values are set by hand. Agent A2 reduces the odds away from lightning, more at night than by day. Agent A3 changes live output weights as a function of the network's own output and stays below recalibration. The sixth query of A1 scores the best on the feedback set, beats both baselines on the check set, and is therefore scored on 2023.

The correction of A1 is a region-dependent shift of the log-odds and can equally be applied outside the network. We therefore fit the same idea as post-processing, $\sigma(az + b + c_1 v_1 + c_2 v_2)$ with A1's two region signals $v_1$ and $v_2$, on the feedback set like the recalibration. This baseline is added post hoc after the runs. Interestingly, A1's hand-set constants lie inside the 95\% intervals of the fitted ones.

All three attempts pass the audit, however all three products return only summarized or encrypted reasoning, which is a limiting factor \citep{Baker2025monitoring,Chen2025reasoningsay}. With access to scores, shortcuts are a known risk \citep{METR2025rewardhacking,ShyamaPrasad2026baitbench}, as the disqualified pilot shows.

\section{How the edit scores}

\begin{figure*}[t]
  \centerline{\includegraphics[width=39pc]{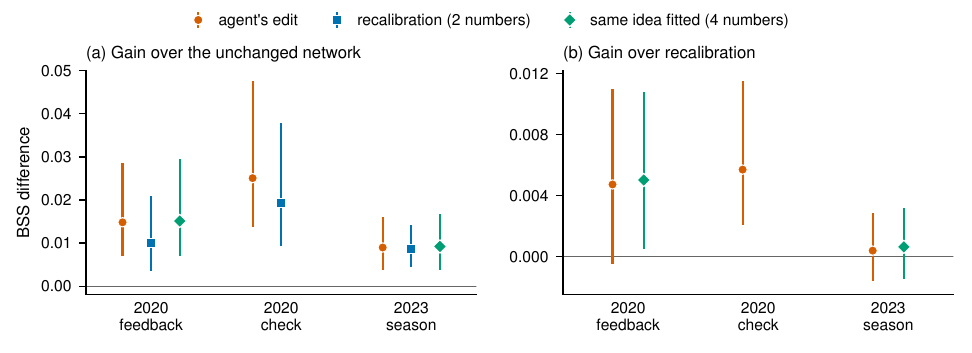}}
  \caption{Margins in Brier skill score (BSS) with 95\% confidence intervals on the three sets. (a) Gain over the unchanged network for the agent's edit, the recalibration, and the same idea as the agent's fitted as post-processing. (b) Gain over recalibration. The edit is selected and both post-processing baselines are fitted on the 2020 feedback set. The fitted idea is not evaluated on the 2020 check set. Intervals originate from a paired block bootstrap over the 23 three-day design blocks of each 2020 set and the 26 calendar weeks of 2023.}\label{f2}
\end{figure*}

Against the unchanged network, the edit is a clear gain on every set. Against recalibration, its gain holds on the 2020 check set and vanishes on 2023 (Fig.~\ref{f2}).

Edit and recalibration both improve on the unchanged network on all three sets, with 95\% confidence intervals that exclude zero (Fig.~\ref{f2}a). On 2023, the edit gains $+0.0090$ in BSS and the recalibration $+0.0086$. Thus, two fitted numbers deliver almost all of the edit's gain.

Against recalibration (Fig.~\ref{f2}b), the edit gains $+0.0047$ ($-0.0005$, $+0.0110$) on the feedback set, where it was selected. On the unselected check set it gains $+0.0057$ ($+0.0021$, $+0.0115$), a margin whose interval excludes zero. On 2023, the margin is $+0.0004$ ($-0.0016$, $+0.0029$). We find no clear evidence of an advantage over recalibration in 2023. The interval bounds any advantage of the edit at $+0.0029$, which is about a third of the recalibration's own gain.

The same idea fitted as post-processing gains $+0.0006$ ($-0.0014$, $+0.0032$) over recalibration on 2023 and $+0.0002$ ($-0.0002$, $+0.0009$) over the edit. There is thus no clear evidence of an advantage of the edit over the recalibration or the fitted idea.

By crop type, the edit still beats recalibration on 2023 in crops without lightning at initialization time but loses in crops with lightning (point estimate, not shown), where it is also worse than the unchanged network. Changed shares of crop types do not explain the shrinking margin.

\section{Discussion}

\subsection{Summary}

We tested whether LLM agents editing the weights of a trained nowcasting network, without training, add skill beyond the unchanged network and a two-parameter recalibration. All three agents built on the over-representation of lightning in the training data, and two made their correction depend on the weather situation. The selected edit raised the BSS on 2023 from 0.093 to 0.102, against 0.101 for recalibration and 0.102 for the same idea fitted as post-processing. Its margin over recalibration fell from $+0.0057$ on the 2020 check set (interval excluding zero) to $+0.0004$ on 2023 (interval bounding it at a third of the recalibration's gain). We find no clear evidence of an advantage over recalibration in 2023.

This is not an outright indictment of weight editing. The edit is a real improvement on the unchanged network. There is simply no clear evidence of an advantage over the correction a researcher would apply anyway.

\subsection{Limitations}

Each agent ran only once. Given the large run-to-run variability of agentic systems \citep{Wiedmann2026systems}, the present experiment cannot reliably rank agents.

We tested one checkpoint, lead time, region, and independent season. Of the reporting items proposed for WSP studies, we lack random-edit controls and a small fine-tuning baseline \citep{Turkoglu2026survey}.

The task description and the recalibration bar were given by design, as realistic context. It became clear only after the runs how strongly they steered all agents toward a calibration fix.

Furthermore, ten scored evaluations are few compared with the source's experiments, whose gains depended strongly on the number of evaluation passes \citep{Takehi2026sparks}. Whether a larger budget yields different edits is open.

Finally, the fitted idea's 2023 score is a second look at the test season and hidden reasoning limits the audits.

\section{Lessons learned}

\subsection{Lesson 1: Weight editing led back to known ground, and that ground is worth pointing out}

The agents did not find a new mechanism or source of skill. They recognized a known bias of case-selected training and combined established corrections against it (sections~3 and~4). As in many WSP and AI-scientist studies, simpler or established methods match the agents' results \citep{Turkoglu2026survey,Yao2026needllm,Beel2025sakana,Pantiukhin2026emulators}. Known ground for WSP, however, is not necessarily known practice in a field. The combination is new to nowcasting (section~3), and the agents derived it from one line of a task description. For nowcasting, the takeaway is that a network trained on case-selected crops can over-forecast by weather regime. Its calibration should be checked by regime and, where needed, corrected as post-processing (here four numbers) rather than inside the weights.

\subsection{Lesson 2: Gains over an unedited network can overstate the added value of weight editing}

On the 2023 season, a two-parameter recalibration recovered nearly all the edit's gain. Comparing the edit only with the unchanged network would overstate the benefit of editing weights. In Earth-system ML, advantages of weight edits and agent-generated methods likewise shrink or disappear against simple, retuned, or fitted corrections \citep{Pantiukhin2026emulators,Lamb2026parameterizations}. Studies assessing the added value of weight editing should therefore specify a conventional post-processing baseline in advance and report the margin over it. Where possible, they should also test whether the agent’s proposed correction can be implemented equally effectively as conventional post-processing.

\subsection{Lesson 3: An improvement on held-out days may not persist across seasons}

The edit outperformed recalibration on the held-out 2020 check days in BSS, with a 95\% confidence interval that excluded zero. On the independent 2023 season, the improvement nearly disappeared (section 4). Although the check days were withheld from the agents, they shared the same season as the feedback days. Confidence intervals estimated within a single season cannot capture year-to-year variability \citep{Roberts2017cv,Wilks2010sampling}. With only two seasons, we cannot determine whether the edit consistently benefits certain weather conditions or whether the favorable result in 2020 arose by chance. We therefore recommend evaluating edits on several withheld seasons, each long enough to estimate differences in skill with sufficient precision \citep{DelSole2014comparing}, and reporting these differences separately for each season.

\section{Outlook}

WSP did not deliver skill beyond post-processing in this test, yet it looks promising. Within hours, from a one-page description and a handful of scores, the agents found a real bias, explained it physically, and implemented the correction as readable additions without breaking what the network had learned. That is evidence of diagnostic value, not yet of a new source of skill beyond known methods.

The three lessons suggest a benchmark for future agents. Starting from a recalibrated network would challenge agents to find improvements beyond routine post-processing. Repeated independent runs would capture run-to-run variability, and evaluation across several withheld seasons would test whether improvements generalize. As new observations become available each year, the benchmark could be renewed with genuinely unseen seasons to limit overfitting.

Beyond that, we can only speculate. Edits that add knowledge the training data does not contain, such as physical constraints or forecasters' rules, could open a route to skill orthogonal to training. Short of that, agents that read weights could help find and understand the biases of ML weather models at all time scales, from nowcasting to global emulators \citep{Pantiukhin2026emulators}. Whether an agent's edit is new skill or a known correction in a new place, only a matched baseline on independent seasons can tell.

\acknowledgments
We gratefully acknowledge computational and data resources provided through the joint high-performance data analytics (HPDA) project ``terrabyte'' of the DLR and the Leibniz Supercomputing Center (LRZ). C.~M. carried out his contributions within the Italia--Deutschland Science-4-Services Network in Weather and Climate (IDEAS4S; SESTO, 4823IDEAP4), funded by the Federal Ministry of Digital and Transport (BMDV). The authors declare no conflicts of interest.

\availstatement
SEVIRI Level 1.5 observations are available from the EUMETSAT Data Store (\url{https://data.eumetsat.int/}) under EUMETSAT licensing conditions. LINET lightning observations are proprietary and available from nowcast GmbH (\url{https://www.nowcast.de/en/}). The evaluation code, protocol, prompts, aggregate results, scanned agent transcripts, attempt reports, the selected edit script, and the original BNN-180 weights will be released in a public repository with a DOI upon publication subject to institutional clearance at DLR.

\bibliographystyle{ametsocV6}
\bibliography{references}

\end{document}

%% file: tables/table1.tex
\begin{table*}[t]
\caption{The three attempts of the main round (A1, A2, A3), one run per product and model. Queries: scored evaluations used on the 2020 feedback set (at most 10). Best BSS: the highest feedback Brier skill score (BSS) of each attempt's scored queries (query number in parentheses), chosen on this set. On the same set the unchanged network scores 0.1039 and the recalibration 0.1140. All three pass the audit for forbidden fitting. The selected edit (bold; attempt A1, query 6) is frozen and evaluated on the 2020 check set and the 2023 season. Two earlier pilot runs under a less precise rule wording are described in section 2.}
\begin{center}
\small
\setlength{\tabcolsep}{3.5pt}
\newcolumntype{P}[1]{>{\raggedright\arraybackslash}p{#1}}
\begin{tabular}{@{}P{6.5pc} c P{10.6pc} P{10.6pc} c@{}}
\topline
Attempt: product, model & Queries & Diagnosis & Edit & Best BSS (query) \\
\midline
A1: Claude Code,\newline Claude Fable 5.2 & 6 of 10 & Selecting training crops for lightning inflates probabilities: strongly on calm sky, little next to storms, in between under cold cloud tops. & Log-odds lowered by ln\,2, 0 and  $\tfrac12$\,ln\,2 in these three regions, routed through two unused channels. Constants are set by hand. & \textbf{0.1188 (6)} \\
A2: Codex,\newline GPT-6.2 Astra & 10 of 10 & Lightning-free areas are over-forecast, less so by day, when new convection forms. & Odds divided by 3 at night and by 1.5 by day where no lightning is nearby, routed through the weakest channels. & 0.1177 (4) \\
A3: Antigravity,\newline Gemini 4 Neon & 10 of 10 & The same selection argument, treated as a function of the network's output. & Output weights of five channels scaled by 1.5, one channel set to zero, output bias $-0.15$. This changes the trained computation. & 0.1132 (10) \\
\botline
\end{tabular}
\end{center}
\label{t1}
\end{table*}

%% file: references.bib
@misc{Takehi2026sparks,
	title = {Sparks of {Weight}-{Space} {Programming}: {LLMs} can natively read \& write neural network weights},
	url = {https://rikiyat.github.io/blog/weight-space-programming/},
	language = {en},
	author = {Takehi, Rikiya and Teoh, Jayden and Zhang, Alex and Khattab, Omar},
	month = nov,
	year = {2026},
    howpublished = {Blog post, MIT CSAIL},
    note = {Accessed 3 December 2026}
}

@misc{Yao2026needllm,
	title = {Do {We} {Really} {Need} an {LLM} for {Weight}-{Space} {Programming}? {A} {Unified} {Forward}-{Only} {Optimization} {Framework} and {Its} {Capability} {Boundaries}},
	doi = {10.48550/arXiv.2611.34612},
	publisher = {arXiv},
	author = {Yao, Lin},
	month = dec,
	year = {2026},
}

@misc{Liu2026computation,
	title = {Computation, not weight access: large language models as auditors of clinical prediction networks},
	doi = {10.48550/arXiv.2611.07847},
	publisher = {arXiv},
	author = {Liu, Zhiyu and Yang, Xinyu},
	month = nov,
	year = {2026},
}

@misc{Li2026whereagent,
	title = {Where {Does} {Weight}-{Space} {Programming} {Help} in {Repairing} {Vision} {Models}?},
	doi = {10.48550/arXiv.2611.28781},
	publisher = {arXiv},
	author = {Li, Zhuangzi and Cai, Shilv and Xiao, Haihong and Pan, Zhiyi and Jin, Jian and Lin, Weisi},
	month = dec,
	year = {2026},
}

@misc{Pantiukhin2026emulators,
	title = {Language-model agents map and edit the weights of climate emulators},
	doi = {10.48550/arXiv.2611.41428},
	publisher = {arXiv},
	author = {Pantiukhin, Dmitrii and Kuznetsov, Ivan and Nowak, Kacper and Shapkin, Boris and Koldunov, Nikolay},
	month = nov,
	year = {2026},
}

@misc{Lamb2026parameterizations,
	title = {Can {LLM} {Agents} {Improve} {Imperfect} {Earth} {System} {Model} {Parameterizations}?},
	doi = {10.48550/arXiv.2611.03543},
	publisher = {arXiv},
	author = {Lamb, Kara D.},
	month = nov,
	year = {2026},
}

@article{Beel2025sakana,
	title = {Evaluating {Sakana}'s {AI} {Scientist}: {Bold} {Claims}, {Mixed} {Results}, and a {Promising} {Future}?},
	volume = {59},
	issn = {0163-5840},
	doi = {10.1145/3769733.3769747},
	number = {1},
	journal = {ACM SIGIR Forum},
	author = {Beel, Joeran and Kan, Min-Yen and Baumgart, Moritz},
	month = oct,
	year = {2025},
	pages = {1--20},
}

@misc{Wiedmann2026systems,
	title = {Agents {Are} {Systems}, {Not} {Models}: {Rethinking} {Agentic} {Evaluation}},
	doi = {10.48550/arXiv.2610.01618},
	publisher = {arXiv},
	author = {Wiedmann, Luis and Girrbach, Leander and Schmid, Cordelia and Akata, Zeynep},
	month = dec,
	year = {2026},
}

@misc{METR2025rewardhacking,
  author       = {Von Arx, Sydney and Chan, Lawrence and Barnes, Beth},
  title        = {Recent Frontier Models Are Reward Hacking},
  year         = {2025},
  howpublished = {METR blog, 5 June 2025},
  url          = {https://metr.org/blog/2025-06-05-recent-reward-hacking/},
  note         = {Accessed 3 December 2026}
}

@misc{ShyamaPrasad2026baitbench,
	title = {{BAITBENCH}: {Measuring} {Agent} {Reward} {Hacking} with {Optional} {Shortcuts} {Planted} in {ML} {Tasks}},
	doi = {10.48550/arXiv.2608.30724},
	publisher = {arXiv},
	author = {Prasad, Pradyumna Shyama and Anto, Meiri and Eshuijs, Leon and Moncarz, Julian and Kislay, Kaustubh and Vazquez, Juan J.},
	month = aug,
	year = {2026},
}

@misc{Baker2025monitoring,
	title = {Monitoring {Reasoning} {Models} for {Misbehavior} and the {Risks} of {Promoting} {Obfuscation}},
	doi = {10.48550/arXiv.2503.11926},
	publisher = {arXiv},
	author = {Baker, Bowen and Huizinga, Joost and Gao, Leo and Dou, Zehao and Guan, Melody Y. and Madry, Aleksander and Zaremba, Wojciech and Pachocki, Jakub and Farhi, David},
	month = mar,
	year = {2025},
}

@misc{Chen2025reasoningsay,
	title = {Reasoning {Models} {Don}'t {Always} {Say} {What} {They} {Think}},
	doi = {10.48550/arXiv.2505.05410},
	publisher = {arXiv},
	author = {Chen, Yanda and Benton, Joe and Radhakrishnan, Ansh and Uesato, Jonathan and Denison, Carson and Schulman, John and Somani, Arushi and Hase, Peter and Wagner, Misha and Roger, Fabien and Mikulik, Vlad and Bowman, Samuel R. and Leike, Jan and Kaplan, Jared and Perez, Ethan},
	month = may,
	year = {2025},
}

@article{King2001logistic,
	title = {Logistic {Regression} in {Rare} {Events} {Data}},
	volume = {9},
	issn = {1047-1987, 1476-4989},
	doi = {10.1093/oxfordjournals.pan.a004868},
	language = {en},
	number = {2},
	journal = {Political Analysis},
	author = {King, Gary and Zeng, Langche},
	month = jan,
	year = {2001},
	pages = {137--163},
}

@article{Saerens2002adjusting,
	title = {Adjusting the {Outputs} of a {Classifier} to {New} a {Priori} {Probabilities}: {A} {Simple} {Procedure}},
	volume = {14},
	issn = {0899-7667},
	doi = {10.1162/089976602753284446},
	number = {1},
	journal = {Neural Computation},
	author = {Saerens, Marco and Latinne, Patrice and Decaestecker, Christine},
	month = jan,
	year = {2002},
	pages = {21--41},
}

@article{Phelps2025platt,
	title = {Using {Platt}’s scaling for calibration after undersampling — limitations and how to address them},
	issn = {2835-8856},
	language = {en},
	journal = {Transactions on Machine Learning Research},
	author = {Phelps, Nathan and Lizotte, Daniel J. and Woolford, Douglas G.},
	month = jun,
	year = {2025},
    url={https://openreview.net/forum?id=80b2zaeTUe},
}

@article{Vannitsem2021statistical,
	chapter = {Bulletin of the American Meteorological Society},
	title = {Statistical {Postprocessing} for {Weather} {Forecasts}: {Review}, {Challenges}, and {Avenues} in a {Big} {Data} {World}},
	volume = {102},
	issn = {0003-0007, 1520-0477},
	doi = {10.1175/BAMS-D-19-0308.1},
	language = {EN},
	number = {3},
	journal = {Bulletin of the American Meteorological Society},
	publisher = {American Meteorological Society},
	author = {Vannitsem, Stéphane and Bremnes, John Bjørnar and Demaeyer, Jonathan and Evans, Gavin R. and Flowerdew, Jonathan and Hemri, Stephan and Lerch, Sebastian and Roberts, Nigel and Theis, Susanne and Atencia, Aitor and Bouallègue, Zied Ben and Bhend, Jonas and Dabernig, Markus and Cruz, Lesley De and Hieta, Leila and Mestre, Olivier and Moret, Lionel and Plenković, Iris Odak and Schmeits, Maurice and Taillardat, Maxime and Bergh, Joris Van den and Schaeybroeck, Bert Van and Whan, Kirien and Ylhaisi, Jussi},
	month = apr,
	year = {2021},
	pages = {E681--E699},
}

@article{Allen2019regime,
	title = {Regime-dependent statistical post-processing of ensemble forecasts},
	volume = {145},
	issn = {1477-870X},
	doi = {10.1002/qj.3638},
	language = {en},
	number = {725},
	journal = {Quarterly Journal of the Royal Meteorological Society},
	author = {Allen, Sam and Ferro, Christopher A. T. and Kwasniok, Frank},
	year = {2019},
	pages = {3535--3552},
}

@article{Wilks2009extending,
	title = {Extending logistic regression to provide full-probability-distribution {MOS} forecasts},
	volume = {16},
	issn = {1469-8080},
	doi = {10.1002/met.134},
	language = {en},
	number = {3},
	journal = {Meteorological Applications},
	author = {Wilks, Daniel S.},
	year = {2009},
	pages = {361--368},
}

@article{Metzl2025physical,
	title = {Physical {Scales} {Matter}: {The} {Role} of {Receptive} {Fields} and {Advection} in {Satellite}-{Based} {Thunderstorm} {Nowcasting} with {Convolutional} {Neural} {Networks}},
	volume = {4},
	issn = {2769-7525},
	doi = {10.1175/AIES-D-25-0035.1},
	language = {EN},
	number = {4},
	journal = {Artificial Intelligence for the Earth Systems},
	publisher = {American Meteorological Society},
	author = {Metzl, Christoph and Vahid Yousefnia, Kianusch and Müller, Richard and Poli, Virginia and Celano, Miria and Bölle, Tobias},
	month = oct,
	year = {2025},
}

@misc{Metzl2026wetbiased,
	title = {How {Wet}-{Biased} {Datasets} {Shape} the {Training} and {Mislead} the {Evaluation} of {Generative} {Precipitation} {Nowcasting}},
	doi = {10.48550/arXiv.2610.26486},
	publisher = {arXiv},
	author = {Metzl, Christoph and Kapsreiter, Stefan and Vahid Yousefnia, Kianusch and Poli, Virginia and Müller, Richard and Krüger, Frank and Bölle, Tobias},
	month = nov,
	year = {2026},
}

@article{VahidYousefnia2024machine,
	title = {A machine-learning approach to thunderstorm forecasting through post-processing of simulation data},
	volume = {150},
	issn = {1477-870X},
	doi = {10.1002/qj.4777},
	language = {en},
	number = {763},
	journal = {Quarterly Journal of the Royal Meteorological Society},
	author = {Vahid Yousefnia, Kianusch and Bölle, Tobias and Zöbisch, Isabella and Gerz, Thomas},
	year = {2024},
	pages = {3495--3510},
}

@article{Leinonen2022seamless,
	title = {Seamless {Lightning} {Nowcasting} with {Recurrent}-{Convolutional} {Deep} {Learning}},
	volume = {1},
	issn = {2769-7525},
	doi = {10.1175/AIES-D-22-0043.1},
	language = {EN},
	number = {4},
	journal = {Artificial Intelligence for the Earth Systems},
	publisher = {American Meteorological Society},
	author = {Leinonen, Jussi and Hamann, Ulrich and Germann, Urs},
	month = nov,
	year = {2022},
}

@article{Breslow1988stratified,
	title = {Logistic {Regression} for {Stratified} {Case}-{Control} {Studies}},
	volume = {44},
	issn = {0006-341X},
	doi = {10.2307/2531601},
	number = {3},
	journal = {Biometrics},
	publisher = {[Wiley, International Biometric Society]},
	author = {Breslow, N. E. and Zhao, L. P. and Fears, Thomas R. and Brown, Charles C.},
	year = {1988},
	pages = {891--899},
}

@article{Fears1986logistic,
	title = {Logistic {Regression} {Methods} for {Retrospective} {Case}-{Control} {Studies} {Using} {Complex} {Sampling} {Procedures}},
	volume = {42},
	issn = {0006-341X},
	doi = {10.2307/2530710},
	number = {4},
	journal = {Biometrics},
	publisher = {International Biometric Society},
	author = {Fears, Thomas R. and Brown, Charles C.},
	year = {1986},
	pages = {955--960},
}

@article{Kober2014aspects,
	title = {Aspects of short-term probabilistic blending in different weather regimes},
	volume = {140},
	issn = {1477-870X},
	doi = {10.1002/qj.2220},
	language = {en},
	number = {681},
	journal = {Quarterly Journal of the Royal Meteorological Society},
	author = {Kober, K. and Craig, G. C. and Keil, C.},
	year = {2014},
	pages = {1179--1188},
}

@article{Platt1999probabilistic,
	title = {Probabilistic {Outputs} for {Support} {Vector} {Machines} and {Comparisons} to {Regularized} {Likelihood} {Methods}},
	volume = {10},
	journal = {Adv. Large Margin Classif.},
	author = {Platt, John},
	month = jun,
	year = {2000},
}

@article{Wilks2010sampling,
	title = {Sampling distributions of the {Brier} score and {Brier} skill score under serial dependence},
	volume = {136},
	issn = {1477-870X},
	doi = {10.1002/qj.709},
	language = {en},
	number = {653},
	journal = {Quarterly Journal of the Royal Meteorological Society},
	author = {Wilks, D. S.},
	year = {2010},
	pages = {2109--2118},
}

@article{Brier1950verification,
	chapter = {Monthly Weather Review},
	title = {{VERIFICATION} {OF} {FORECASTS} {EXPRESSED} {IN} {TERMS} {OF} {PROBABILITY}},
	volume = {78},
	issn = {1520-0493, 0027-0644},
	doi = {10.1175/1520-0493(1950)078<0001:VOFEIT>2.0.CO;2},
	language = {EN},
	number = {1},
	urldate = {2026-12-18},
	journal = {Monthly Weather Review},
	publisher = {American Meteorological Society},
	author = {Brier, Glenn W.},
	month = jan,
	year = {1950},
	pages = {1--3},
}

@article{DelSole2014comparing,
	title = {Comparing {Forecast} {Skill}},
	volume = {142},
	issn = {1520-0493, 0027-0644},
	doi = {10.1175/MWR-D-14-00045.1},
	language = {EN},
	number = {12},
	journal = {Monthly Weather Review},
	publisher = {American Meteorological Society},
	author = {DelSole, Timothy and Tippett, Michael K.},
	month = dec,
	year = {2014},
	pages = {4658--4678},
}

@article{Cintineo2022probsevere,
	chapter = {Weather and Forecasting},
	title = {{ProbSevere} {LightningCast}: {A} {Deep}-{Learning} {Model} for {Satellite}-{Based} {Lightning} {Nowcasting}},
	volume = {37},
	issn = {1520-0434, 0882-8156},
	doi = {10.1175/WAF-D-22-0019.1},
	language = {EN},
	number = {7},
	journal = {Weather and Forecasting},
	publisher = {American Meteorological Society},
	author = {Cintineo, John L. and Pavolonis, Michael J. and Sieglaff, Justin M.},
	month = jul,
	year = {2022},
	pages = {1239--1257},
}

@misc{Turkoglu2026survey,
	title = {Weight-{Space} {Programming} with {Large} {Language} {Models}: {A} {Survey}},
	doi = {10.20944/preprints202611.2644.v1},
	language = {en},
	urldate = {2026-12-18},
	publisher = {Preprints},
	author = {Türkoğlu, Bahaeddin},
	month = nov,
	year = {2026},
}

@article{Kunsch1989jackknife,
	title = {The {Jackknife} and the {Bootstrap} for {General} {Stationary} {Observations}},
	volume = {17},
	issn = {0090-5364, 2168-8966},
	doi = {10.1214/aos/1176347265},
	language = {en},
	number = {3},
	journal = {The Annals of Statistics},
	publisher = {Institute of Mathematical Statistics},
	author = {K{\"u}nsch, Hans R.},
	month = sep,
	year = {1989},
	pages = {1217--1241},
}

@article{Wilks1997resampling,
	chapter = {Journal of Climate},
	title = {Resampling {Hypothesis} {Tests} for {Autocorrelated} {Fields}},
	volume = {10},
	issn = {0894-8755, 1520-0442},
	doi = {10.1175/1520-0442(1997)010<0065:RHTFAF>2.0.CO;2},
	language = {EN},
	number = {1},
	journal = {Journal of Climate},
	publisher = {American Meteorological Society},
	author = {Wilks, D. S.},
	month = jan,
	year = {1997},
	pages = {65--82},
}

@article{Hamill1999hypothesis,
	chapter = {Weather and Forecasting},
	title = {Hypothesis {Tests} for {Evaluating} {Numerical} {Precipitation} {Forecasts}},
	volume = {14},
	issn = {1520-0434, 0882-8156},
	doi = {10.1175/1520-0434(1999)014<0155:HTFENP>2.0.CO;2},
	language = {EN},
	number = {2},
	journal = {Weather and Forecasting},
	publisher = {American Meteorological Society},
	author = {Hamill, Thomas M.},
	month = apr,
	year = {1999},
	pages = {155--167},
}

@article{Roberts2017cv,
	title = {Cross-validation strategies for data with temporal, spatial, hierarchical, or phylogenetic structure},
	volume = {40},
	issn = {0906-7590},
	number = {8},
	journal = {Ecography},
	publisher = {[Nordic Society Oikos, Wiley]},
	author = {Roberts, David R. and Bahn, Volker and Ciuti, Simone and Boyce, Mark S. and Elith, Jane and Guillera-Arroita, Gurutzeta and Hauenstein, Severin and Lahoz-Monfort, José J. and Schröder, Boris and Thuiller, Wilfried and Warton, David I. and Wintle, Brendan A. and Hartig, Florian and Dormann, Carsten F.},
	year = {2017},
	pages = {913--929},
    doi = {https://doi.org/10.1111/ecog.02881},
}

@article{Dwork2015reusable,
	title = {The reusable holdout: {Preserving} validity in adaptive data analysis},
	volume = {349},
	doi = {10.1126/science.aaa9375},
	number = {6248},
	urldate = {2026-12-18},
	journal = {Science},
	publisher = {American Association for the Advancement of Science},
	author = {Dwork, Cynthia and Feldman, Vitaly and Hardt, Moritz and Pitassi, Toniann and Reingold, Omer and Roth, Aaron},
	month = aug,
	year = {2015},
	pages = {636--638},
}

@article{schmetz_introduction_2002,
	title = {{AN} {INTRODUCTION} {TO} {METEOSAT} {SECOND} {GENERATION} ({MSG})},
	volume = {83},
	issn = {0003-0007, 1520-0477},
	doi = {10.1175/1520-0477(2002)083<0977:AITMSG>2.3.CO;2},
	language = {en},
	number = {7},
	journal = {Bulletin of the American Meteorological Society},
	author = {Schmetz, Johannes and Pili, Paolo and Tjemkes, Stephen and Just, Dieter and Kerkmann, Jochen and Rota, Sergio and Ratier, Alain},
	month = jul,
	year = {2002},
	pages = {977--992},
}

@article{betz_linetinternational_2009,
	series = {13th {International} {Conference} on {Atmospheric} {Electricity}},
	title = {{LINET}—{An} international lightning detection network in {Europe}},
	volume = {91},
	issn = {0169-8095},
	doi = {10.1016/j.atmosres.2008.06.012},
	number = {2},
	journal = {Atmospheric Research},
	author = {Betz, Hans D. and Schmidt, Kersten and Laroche, Pierre and Blanchet, Patrice and Oettinger, Wolf P. and Defer, Eric and Dziewit, Z. and Konarski, J.},
	month = feb,
	year = {2009},
	pages = {564--573},
}

@article{Ukkonen2019,
    author = {Ukkonen, Peter and Mäkelä, Antti},
    title = {Evaluation of Machine Learning Classifiers for Predicting Deep Convection},
    journal = {Journal of Advances in Modeling Earth Systems},
    volume = {11},
    number = {6},
    pages = {1784-1802},
    doi = {10.1029/2018MS001561},
    year = {2019}
}
